\documentclass[twocolumn,prl,superscriptaddress]{revtex4-2}%
\usepackage{graphicx}
\usepackage{dcolumn}
\usepackage{bm}
\usepackage{amsmath}
\usepackage{amsfonts}
\usepackage{amssymb}
\usepackage[colorlinks=true, linkcolor=blue, citecolor=blue, urlcolor=blue]{hyperref}
\begin{document}

\title{3D Optical Tracking of the Magnetization Vector of Hyperpolarized $^3$He  during NMR}

\author{Pierre-Jean Nacher}\email[{Contact author: }]{nacher@lkb.ens.fr}
\author{Genevi\`eve Tastevin}
\affiliation{Laboratoire Kastler Brossel, 
ENS-Universit\'e PSL, CNRS, Sorbonne Universit\'e, Coll\`ege de France, 24 rue Lhomond, 75005 Paris, France}

\author{Christopher P.\ Bidinosti}\email[{Contact author: }]{c.bidinosti@uwinnipeg.ca}
\affiliation{Department of Physics, University of Winnipeg, Winnipeg, MB R3B 2E9, Canada}

\date{\today}

\begin{abstract}
Spin-conserving metastability exchange collisions in hyperpolarized $^3$He gas and $^3$He--$^4$He gas mixtures allow for a real-time measure  of the nuclear spin polarization  of the ground state via optical polarimetry of the metastable state.  This can be performed in three orthogonal directions simultaneously, providing a means to track the magnetization vector on the Bloch sphere.  Unlike inductive detection, or indeed the use of any external magnetometer, this process is unobscured by the application of rf fields and thus gives rise to a new tool for characterizing NMR pulses as well as 
an entirely new vista on the NMR process itself.
Experiments at low magnetic field (10--200~$\mu$T) confirm the field dependence of the optical measurement response predicted in the 1970's for $^3$He gas and yield promising results in He gas mixtures. 
The potential strength and utility of 3D optical tracking is demonstrated for complex travel on the Bloch sphere produced via composite pulses, using both circular and linear polarized rf fields. 
\end{abstract}

\maketitle

\paragraph{Introduction}

Pulsed nuclear magnetic resonance (NMR) is a powerful and ubiquitous tool, employed in physics, chemistry, biology, medicine and beyond.  Despite its roughly 75 years of history and countless innovations, the direct observation of the nuclear spin magnetization during the course of an rf pulse has proven to be impractical (if not impossible) due to the overwhelming coupling of the rf field to the detection device -- be it an induction coil or any other type of magnetometer.  As a result, the characterization of pulse quality and systematics -- and indeed the physics of the spin tipping process itself -- has always had to be inferred from the magnitude and phase of the transverse magnetization before and after a pulse.  

Interestingly, the possibility to probe the nuclear spin polarization during transient or sustained precession was
mentioned as early as 60 years ago for optically pumped $^3$He gas~\cite{Colegrove1963,Donszelmann1971} 
or $^{199}$Hg vapor~\cite{Kastler1967} but was never previously developed or demonstrated as a practical tool to the best
of our knowledge.
The spin-1/2 nucleus of $^3$He is extremely well-shielded from local perturbations and  thus has very long lifetimes for spin polarization and coherence~\cite{Gentile17}, suitable for such an application.
Moreover, a weak discharge in low-pressure He gas mildly populates the 2$^3$S
metastable state and spin-conserving collisions between 2$^3$S-state and ground-state atoms provide an efficient tool for 
(i) polarizing $^3$He via metastability-exchange optical pumping (MEOP) and (ii) probing $^3$He polarization via absorption-based optical detection in the 2$^3$S state~\cite{Gentile17}.

Here we report a first demonstration of a 3D optical measurement of the nuclear spin magnetization vector in pulsed NMR
experiments that relies on such polarimetry and yields precise results. We have probed the relevant operating parameters over the range $\sim 10-200~\mu$T, confirming their expected field dependency for pure $^3$He~\cite{DupontRoc1973I}. We also show that isotopic mixtures of  $^3$He and $^4$He provide a potentially interesting alternative system. 
We demonstrate that various 3D trajectories on the Bloch sphere can be continuously tracked optically in helium gas.  
Very high SNR is achieved even when using a simple experimental system in an unshielded environment.

Overall, our approach may provide a simple yet highly-accurate testbed for exploring and quantifying the real-time
response of a 2-level spin system to rf driving fields. This is of particular interest for low field applications of NMR, where pulse imperfections and the breakdown of the rotating wave approximation, for example, can lead to quite marked departures from expected trajectories on the Bloch sphere~\cite{Bidinosti2022}. Applications involving more sophisticated rf fields and/or pulse trains are ideal target areas as well, requiring careful quantitative
assessment and optimal adjustment.  Examples include rf field gradient encoding methods~\cite{Nacher2020,Sappo2027} and composite pulses for quantum control~\cite{Gong2026,Kukita2024,Jones2024}. 

\paragraph{Experimental}
Two sealed Pyrex glass cylindrical cells are used in this work. The
46-mm-I.D., 45-mm inner length cells had been prepared in the 1990s 
and their gas contents had to be assessed because of the permeation of helium
across Pyrex glass walls \footnote{A loss rate of $\sim $1\%/year can be
expected for the surface-to-volume ratio and wall thickness of our
cells~\cite{Norton1957}. The remaining gas density was inferred
from measurements of diffusion-induced
relaxation in applied magnetic-field gradients.}. 
One cell contains pure $^{3}$He of density $N_3=9.40\times10^{16}$~atoms/cm$^3$, 
the other cell a $^{3}$He--$^{4}$He mixture with total density $N_3+N_4=1.29\times10^{17}$~atoms/cm$^3$ and isotopic ratio $N_{3}/N_{4}=2.1$.
The discharge populating the 2$^{3}$S level is sustained applying a 
$\sim$3-MHz high voltage to a pair of external ring electrodes.

\begin{figure}[th]
\includegraphics[width=0.99\columnwidth]{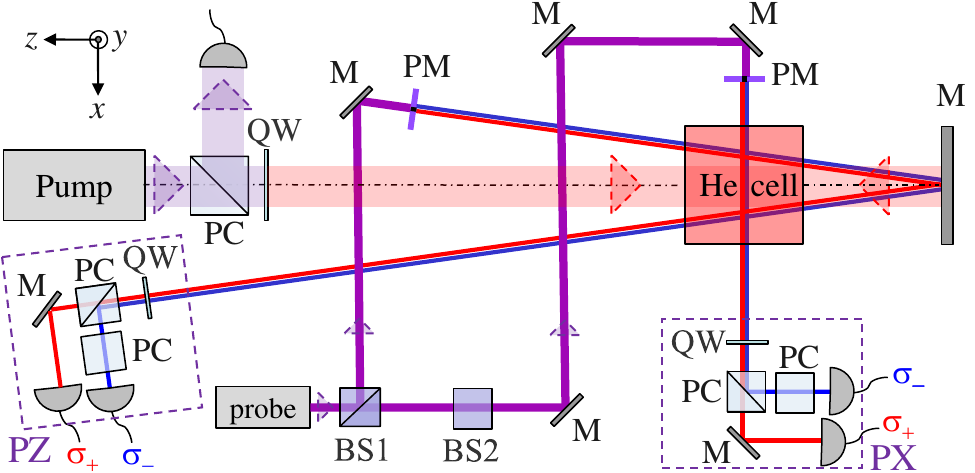}
\caption{Schematic top view of the optical setup in the horizontal $xz$ plane (not to scale). M: mirror; PC: polarizing cube; QW:
quarter-wave plate; PM: polarizing mask, see text; BS1, BS2: beam-splitting cubes; BS2 deflects the off-plane third probe beam, not shown. Light beam polarizations are color-coded (purple: linear, red/blue: circular, $\sigma_{+/-}$). PX, PZ: optical polarimeters, allowing circular analysis (QW axes at $45^{\circ}$ of the $y$-axis) and collimation into plastic fibers.}%
\label{fig:setupFS}%
\end{figure}

MEOP of $^{3}$He atoms is performed
using a broadband fiber laser~\cite{Tastevin2004} tuned to an efficient
2$^{3}$S-2$^{3}$P$_{0}$ transition component at 1083~nm~\cite{Gentile17}. Collimated pump light (Gaussian beam, 16-mm-diameter at $1/e^{2}$) is circularly polarized and double-passes the cylindrical gas cell (Fig.~\ref{fig:setupFS}). %
With 0.6~W of
incident pump power and a weak rf discharge in the gas, a nuclear polarization
$P\sim 0.3$ is routinely obtained in our cells with a build-up time constant
of 5--10~s.

Optical measurement of nuclear polarization relies on absorption polarimetry
of weak circularly polarized probe beams also tuned to one of the 2$^{3}%
$S--2$^{3}$P$_{0}$ transition components~\footnote{Typically the D0 line component (2$^{3}$S-2$^{3}$P$_{0}$) for $^{4}$He atoms, and the C8 or C9 line component for $^{3}$He atoms in the 2$^{3}$S, $F=1/2$ or 3/2 hyperfine energy level, respectively~\cite{Gentile17}}. 
Light from a single-frequency
DBR diode \footnote{A 120-mW Thorlabs DBR Fiber-Pigtailed Laser was used slightly above threshold (10~mW).} is collimated to a
8-mm-diameter beam that is split into three probe beams crossing the gas cell along
perpendicular directions (Fig.~\ref{fig:setupFS}). Along the $z$-axis a small angle
is used to accommodate the pumping light beam, and double-pass yields increased
absorption and signal-to-noise ratio (SNR). 
Each probe beam power
is attenuated to $\sim$100~$\mu\mathrm{W}$ to negligibly affect the measured
gas polarization. 
Beams are diaphragmed and split by polarizing masks (PM in
Fig.~\ref{fig:setupFS}) into non-overlapping
parts of opposite circular polarizations in order to obtain robust
measurements of  nuclear polarization \cite{Talbot2011}. The transmittance of
the gas for the probe beams is assessed
using three static circular polarimeters. 
The separated polarization components are collimated into multimode plastic fibers for remote detection by
BP104F photodiodes. 

The magnetic field in the He cell is controlled using two sets of coils. A
set of large coils generates a static field that compensates the
Earth's transverse field components, which yields a total field $\bm{B}$ 
along the $z$-axis (see Fig.~\ref{fig:Bench} in End Matter and
description in Ref.~\cite{Nacher2024}). 
Field fluctuations and drifts that occur mostly along the $y$-axis are reduced to about
50~nT RMS by a field lock using a LSM303DLHC magnetoresistance magnetometer~\cite{Schulz2019}. A more compact set of
coils is used to apply time-dependent $\bm{B}_{1}$ fields, 
in particular rf pulses for NMR experiments. Details about these coils are given in the End Matter.
Currents are driven in the $\bm{B}_{1}$-coils using the
gradient-control unit of an NMR console (Tecmag Apollo LF) and in-house
current amplifiers.

Simultaneous 16-bit data conversion is performed by two six-channel
DT9816S data acquisition devices paced by a common 100-kHz clock. The six amplified
photodiode signals, the $\bm{B}_{1}$-current monitor signals from the current
amplifiers, and a TTL signal from the NMR console time-stamping the
$\bm{B}_{1}$-current pulses are recorded. Three digital output channels of one of the
devices are used for additional control of the experiment: interrupting the
pump beam, triggering the NMR console, and turning off the discharge in the cell. The
timing of these controls and the recording of the data are managed using the
DT Measure Foundry software. 
Typical experiments comprise a 30-s MEOP phase to polarize the gas, followed by a 0.6-s signal recording. A variety of  
$\bm{B}_{1}$-fields are applied during the first 0.5~s of the latter period before the discharge is turned off to assess gas transmittance. 
The raw data from the polarimeters are processed using a compiled code that 
yields the three components of an apparent
nuclear polarization vector $\bm{P}^*$ for ground-state atoms (see the End Matter) that, as we show, can be quantitatively linked to the 
actual polarization vector $\bm{P}$.

\begin{figure}[th]
\includegraphics[width=0.99\columnwidth]{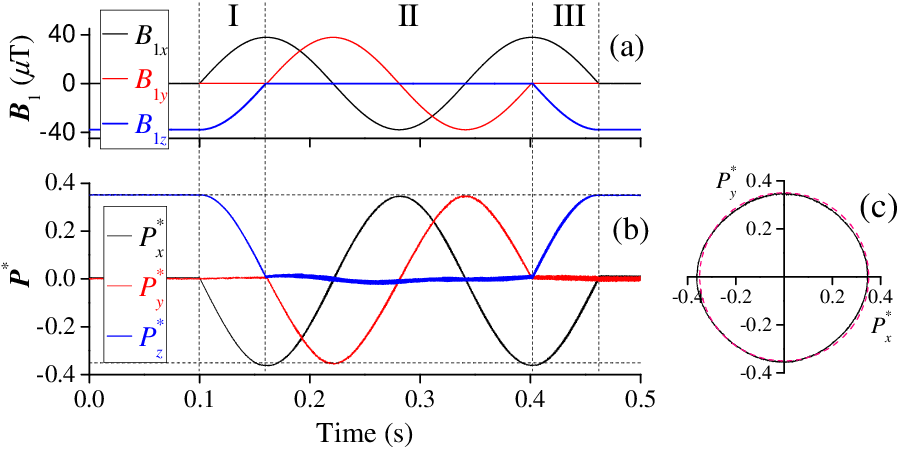}\caption{
Components of (a) the $\bm{B}_{1}$-field and (b) the apparent polarization $\bm{P}^*$ 
recorded when nuclear polarization is slowly rotated from the $z$- to the
$x$-axis (I), then in the $xy$-plane (II), and back to the $z$-axis (III). The in-plane trajectory
(c) of $\bm{P}^*$ during phase II only weakly
deviates from the expected circle (dotted line).}%
\label{fig:ASR}%
\end{figure}

\paragraph{Results of Adiabatic Spin-Rotation Experiments}
In these experiments the field of the large coils nullifies all three Earth's field
components (so $B=0$) and the $\bm{B}_{1}$ coils are used to apply a field of constant
magnitude and slowly changing direction. 
$\bm{B}_{1}$ is antiparallel to the $z$-axis
during the MEOP phase, then rotated at a frequency $f_{\mathrm{rot}}$ to
adiabatically drive the nuclear magnetization along a chosen path, such as
full turns in one of the $zx,$ $zy,$ or $xy$ planes. Figure~\ref{fig:ASR} displays
an example of slow rotations ($f_{\mathrm{rot}}=4.2$~Hz) for which 
$\bm{B}_{1}$ is successively aligned with all three axes. %
The components $P^*_{x,y,z}$ of the apparent polarization 
are found to almost perfectly track those of $\bm{B}_{1}$.
Small additional oscillations at the Larmor frequency 
(1.33~kHz for 40~$\mu$T) are found to depend on the imperfect adiabaticity, as
expected. For each kind of planar travel, small deviations from the expected
trajectories are also found at frequencies $f_{\mathrm{rot}}$ and
$2f_{\mathrm{rot}},$ that may be attributed to imperfect
alignment of probe beams, imperfect cancellation of $\bm{B}$ components,
and/or imperfect circular analysis by the polarimeters. 
Still, the $P^*_{x,y,z}$ data closely match the three components of the $\bm{B}_{1}$-driven ground-state polarization vector $\bm{P}$ and the sensitivities of the polarimeters to quasi-static polarizations differ by less
than 1\%. Accurate 3D optical tracking is straighforwardly achieved in this scenario with $\bm{P}^*=\bm{P}$.

\paragraph{Results of Pulsed NMR Experiments}
Pulsed NMR experiments reported in this Letter 
are performed with $B_z=10$--$200~\mu\mathrm{T}$ and
typically consist of a 100-ms
pulse-free interval for the assessment of the prepared longitudinal polarization, 
then a first resonant rf pulse P1 applied using the $B_{1x}$ and/or $B_{1y}$ coils, a second
pulse-free interval, a $\pi/2$ rf pulse P2, and the observation of free Larmor precession signals.
An example of the entire procedure is shown in Fig.~\ref{fig:NMRdata} of the End Matter. 
For the longitudinal nuclear polarization along the static field, $P^*_{z}=P_{z}$, as expected from the previous study. 
The apparent transverse polarization vector $\bm{P}^*_{\perp}$, however, has an amplitude and a spatial phase that differ 
from those expected for $\bm{P}_{\perp}$.
These facts are indeed related, and basically result from the large difference in precession frequencies
for the ground-state nuclear magnetization and the hyperfine orientation of the probed metastable-state
level \cite{Donszelmann1971,DupontRoc1973I}. 
Using for convenience a complex representation of the transverse polarization components,  
\begin{equation}
\tilde{P}^*_{\perp} =\tilde{c}~\tilde{P}_\perp , \label{JDR2}
\end{equation}
where the complex coupling coefficient $\tilde{c}$ for $^3$He depends on the probed 2$^3$S-state hyperfine level with the associated field dependence determined from 
Eq.~3.6 of Ref.~\cite{DupontRoc1973I}.

\begin{figure}[thb]
\includegraphics[width=0.99\columnwidth]{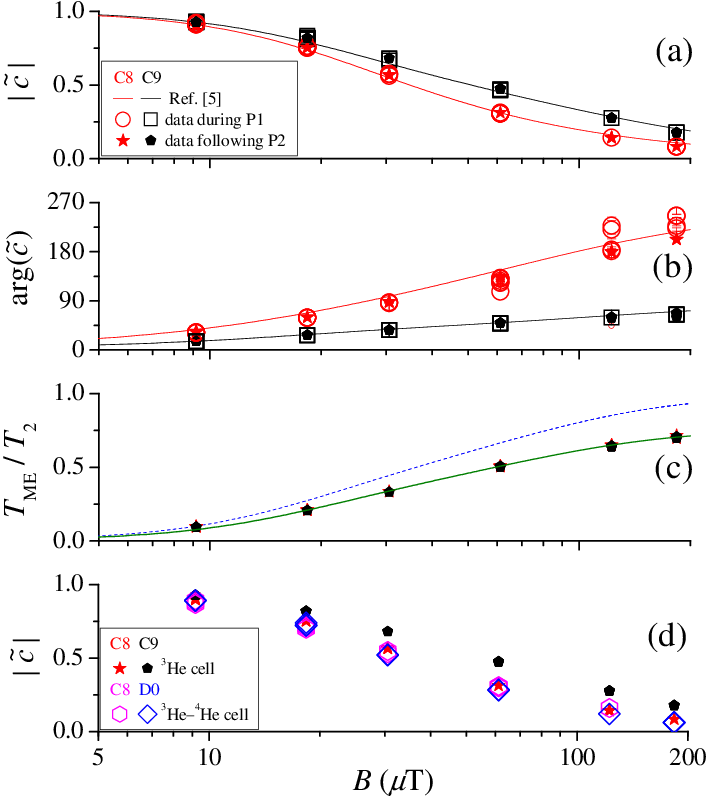}%
\caption{Compiled
results of pulsed NMR experiments (symbols; corresponding Larmor frequencies: 
0.3--6~kHz) and computed results of Ref.~\cite{DupontRoc1973I} (lines). 
(a-c): Results for the pure $^{3}$He
cell. (d): Attenuation factor data for the $^{3}$He-$^{4}$He cell are compared to those
of (a). Two probing line components~\cite{Note2} are compared for each cell.}%
\label{fig:datavsJDR}%
\end{figure}

Series of measurements performed at 
different field values yield the reproducible data plotted in Fig.~\ref{fig:datavsJDR}.
The attenuation factor $|\tilde{c}|$ and phase shift $\arg(\tilde{c})$ 
observed during the forced nutation of P1 (open symbols in
Fig.~\ref{fig:datavsJDR}) are indeed found to agree with those extracted
from the free precession following P2 (solid symbols). The field dependence of  
$\tilde{c}$ in Eq.~\ref{JDR2} involves the dimensionless parameter $\omega_{\mathrm{m}}\tau$ used in Ref.~\cite{DupontRoc1973I}, where
$\omega_{\mathrm{m}}=\left|\gamma_{\mathrm{m}}\right|B$ is the angular frequency
of the electronic spin
in the metastable state of $^{4}$He ($\left|\gamma_{\mathrm{m}}\right|/2\pi=28~\mathrm{kHz}%
/\mu\mathrm{T}$) and $\tau=1/(k_{\mathrm{ME}}N_{3})$ the metastability-exchange (ME) time 
evaluated using the value of the ME rate $k_{\mathrm{ME}}$ at 293~K~\cite{Gentile17}.
In our $^{3}$He cell, $\omega_{\mathrm{m}}\tau=1$ for
80~$\mu\mathrm{T}$ (2.6~kHz), which sets a typical field above which significant attenuation is observed. 
All $^{3}$He data are found to agree well with the computed values.

As regards the free precession damping rates displayed in Fig.~\ref{fig:datavsJDR}c, they
are scaled to the ME rate defined here as $1/T_{\mathrm{ME}}=k_{\mathrm{ME}}\,n_{3,z}$ in which
$n_{3,z}$ is the average number density of $^{3}$He atoms in the metastable
state inferred from $z$-probe transmittance data. The computed curve (dotted line,
Eq. 3.8 of Ref.~\cite{DupontRoc1973I}) has a probe-line-independent
increase from 0 to 1 for increasing field that differs
from experimental data. However, a simple scaling of the computed curve yields																							  
the solid line that agrees well with our results. 
The optimal scaling factor (0.76) plausibly accounts for the ratio between the \emph{volume-averaged} value $n_{3}$ relevant for computing $T_{\mathrm{ME}}$ and the value $n_{3,z}$ used here (2$^3$S-state atoms de-excite and their density vanishes at cell walls, therefore probing near the cell $z$-axis yields $n_{3,z}>n_{3}$). 

Finally, note that data obtained for the $^{3}$He-$^{4}$He cell
(Fig.~\ref{fig:datavsJDR}d) display similar overall variations of the attenuation factors with
magnetic field. Isotopic mixtures can thus be used for
optically-detected NMR experiments in a similar range of magnetic fields and gas
pressures. 

\begin{figure*} [hbt] %
\includegraphics[trim=0 0 0 0, clip=true, width=2.\columnwidth]{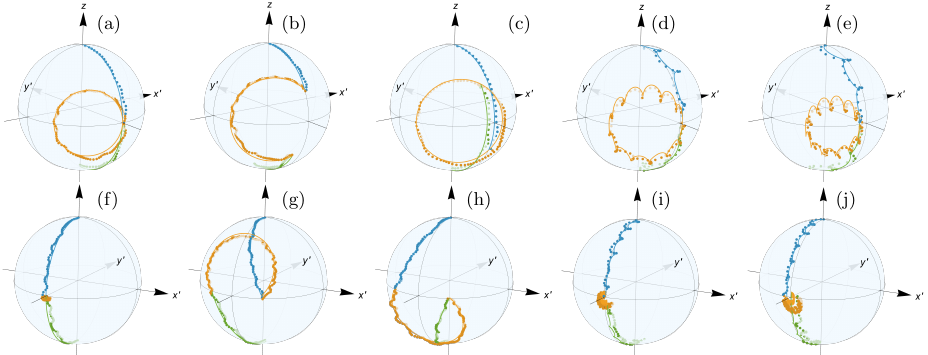}
\caption{Trajectories of the 
polarization vector on the Bloch sphere during AFR ($90_0$--$360_{120}$--$90_0$, top row) and ROR ($90_0$--$240_{90}$--$90_0$, bottom row) composite pulses applied at $f=595$~Hz, on-resonance except (g-h). Experimental data (points) and simulation results (lines) are color-coded (blue, yellow, green) with respect to the order of the pulse elements. (a-c): Circularly-polarized (CP) rf field of amplitudes $B_{1,\mathrm{n}}$, $0.7 B_{1,\mathrm{n}}$, and $1.3 B_{1,\mathrm{n}}$, respectively, with $B_{1,\mathrm{n}}=B_f/6$.  (f-h): Nominal CP rf field $B_{1,\mathrm{n}}=B_f/12$ with static field magnitudes $B_f$, 0.963$B_f$, and 1.037$B_f$, respectively. (d, i):  Linearly-polarized (LP) rf field $B_{1x}=2B_{1,\mathrm{n}}$, $B_{1y}=0$. (e, j): LP rf field $B_{1x}=0$, $B_{1y}=2B_{1,\mathrm{n}}$. }
\label{fig:wide}
\end{figure*}

\paragraph{Examples of 3D magnetization trajectories for selected composite pulses}
Composite pulses, developed in NMR since the 1970s, combine rotations of magnetization to achieve a targeted rotation with better robustness to imperfections of pulse parameters than a single rotation. Figure \ref{fig:wide} demonstrates the 3D tracking potential of optical detection when the pulse P1 in Fig.~\ref{fig:NMRdata} is a composite pulse that chains three rotations. Each element in a composite pulse is usually denoted $\theta_{\phi_\mathrm{p}}$, characterized by its nominal rotation angle $\theta $ and the pulse phase $\phi_\mathrm{p}$ that sets the direction of the rotation axis in the rotating frame (End Matter, Eq.~\ref{Eq:B1CP}). 

Results are displayed for two kinds of pulses: an amplitude factor robust (AFR) pulse mentioned by Tycko et al.~\cite{Tycko1985} as coming from Levitt~\cite{Levitt1982}, and a resonance offset robust (ROR) pulse discussed by Freeman 
et al.~\cite{Freeman1980}. For all examples, experimental data (polarizations $\bm{P}$ obtained using Eq.~\ref{JDR2}) and numerical solutions of Bloch's equation agree quite well. %

The top row in Fig.~\ref{fig:wide} displays examples of magnetization trajectories on the Bloch sphere for the AFR pulse $90_0 \mbox{--} 360_{120} \mbox{--} 90_0$ starting and ending with 90$^\circ$ rotations around the $x^\prime$ axis and an intermediate full rotation around a suitably chosen direction. The mechanism explaining the robustness of this combination with respect to the pulse amplitude is clearly illustrated, and the final landing point is very close to the South Pole of the Bloch sphere ($B_{1}$ is varied by $\pm 30\%$ in Figs.~\ref{fig:wide}a--c with respect to the nominal amplitude $B_{1,\mathrm{n}}$ defined in the End Matter). The d and e trajectories for this pulse are those obtained for an oscillating (linearly-polarized) rather than a rotating (circularly-polarized) rf field. The rotating-wave approximation breakdown is very prominent, with trajectories displaying the expected features and a strong sensitivity to the oscillating field start phase \cite{Bidinosti2022}. 

The bottom row in Fig.~\ref{fig:wide} displays trajectories recorded for the ROR pulse $90_0 \mbox{--} 240_{90} \mbox{--} 90_0$ for which the intermediate pulse has been designed to compensate the off-resonance effects on all rotations. The compensation 
is evidenced on plots f--h, for relevant relative field offsets $(B-B_f)/B_{1,\mathrm{n}}$ of $\pm 44\%$, where $B_f$ is the associated magnetic field value of the rf frequency $f$. 
Here again, deviations from smooth trajectories are clearly visible for linearly-polarized pulses (i and j), with smaller and more numerous cusps corresponding to the chosen twice weaker rf amplitude than in the top row.

\paragraph{Discussion}
Simple 3D control of applied rf fields and 3D tracking of the driven nuclear magnetization have been demonstrated. 
In pure $^3$He gas, probing the $F=3/2$ level using the C9 line component is preferred because of the more sensitive polarization measurement~\cite{Talbot2011} and of the stronger coupling of its orientation to that of the ground state (Figs.~\ref{fig:datavsJDR}a and b).
With long enough relaxation times in the gas discharge ($T_1 \simeq 100$~s for $P_z$, $T_2 \simeq 1$~s for $P_\perp$), operation at NMR frequencies of $\simeq 1$~kHz for our gas densities (hence ME rates) offers a suitable testbed for characterizing the action of very elaborate pulse sequences. 

The resonant absorption polarimetry used in this work yields high-SNR quantitative polarization measurements. It does not involve probe modulation techniques often used in off-resonance Faraday rotation measurements of polarization%
\footnote{Faraday rotation measurements of the linear polarization of a non-resonant probe beam are normally used with optically thick samples, for instance to monitor the polarization of the alkali atoms in spin-exchange optical pumping of noble gases. It is also used in some works for MEOP situations \cite{Wang2024,Lu2025,Wu2026}, making use of a small detuning from resonance, of the order of the Doppler width parameter.}%
\cite{Wang2024,Lu2025,Wu2026}, that add significant instrumental complexity and introduce bandwidth limitations.

The small artifacts observed so far (deviations from expectations in Figs.~\ref{fig:ASR} and \ref{fig:wide}) are expected to be further reduced with better control of  the $\bm{B}$-field orientation and stability, of the geometry of the probe beams, and of the polarimetry.

Finally, using isotopic helium mixtures as samples may add flexibility in the choice of operating parameters. The D0 line component probing $^4$He atoms has an enhanced absorption and a good sensitivity for MEOP polarimetry~\cite{Talbot2011}. Moreover, high nuclear polarizations can be achieved in isotopic mixtures with the moderate pump power of a laser diode~\cite{Stoltz1996}. A detailed study of ME-induced couplings of transverse magnetization in the metastable levels of $^3$He and $^4$He will be reported elsewhere.

\begin{acknowledgments}
We wish to acknowledge the contribution of Franck Lalo\"e for enlightening and fruitful discussions. CPB is grateful for support from the CNRS. 
\end{acknowledgments}

\appendix
\section{END MATTER}
\begin{figure}[h]
\includegraphics[width=0.99\columnwidth]{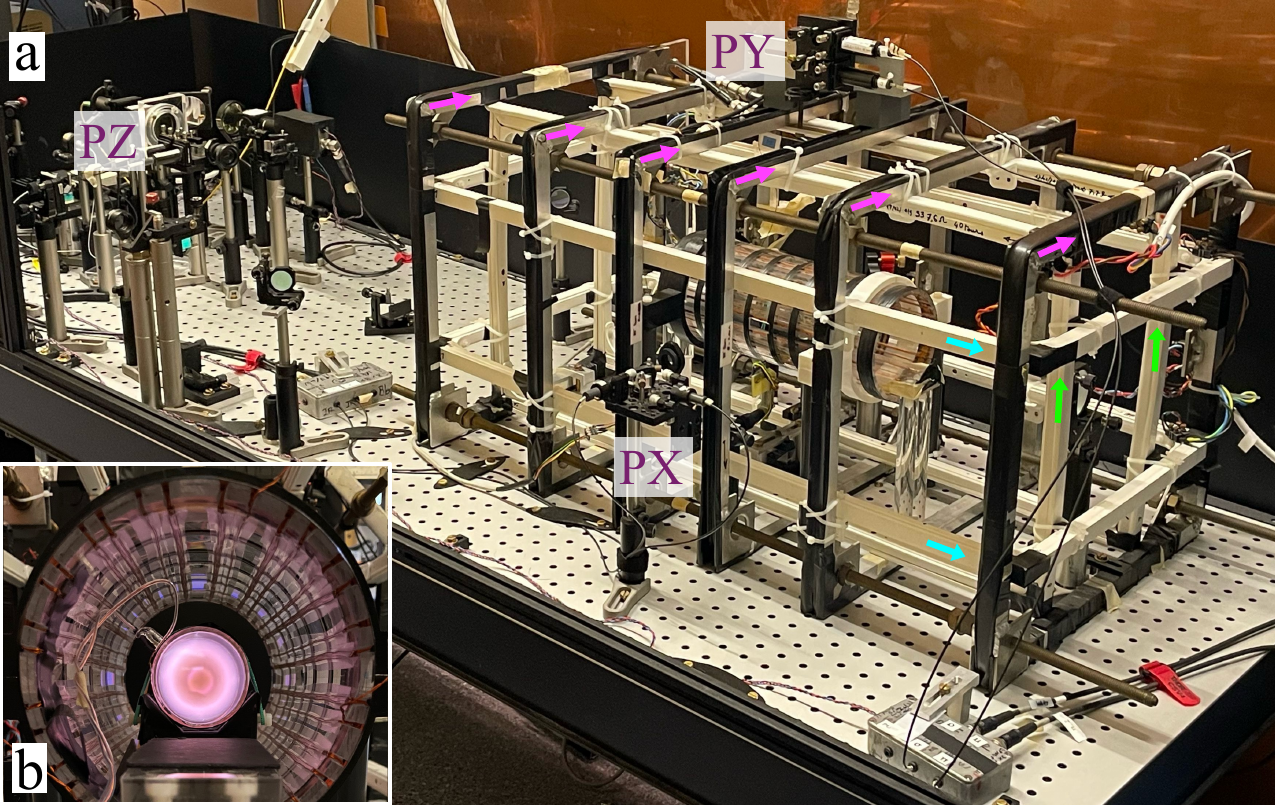}\caption{Photographs
of the setup. (a): View of the benchtop elements. Each polarimeter is labeled according to the axis of detection: PX, PY, or PZ. The current loops (and directions of flow) inside the static field coils are indicated by arrows: $B_\mathrm{x}$ (green), $B_\mathrm{y}$ (cyan), $B_\mathrm{z}$ (pink). (b): Axial view of a $^{3}$He cell (discharge on) inside the Lucite former of the $\bm B_{1}$ coils.}%
\label{fig:Bench}%
\end{figure}

\paragraph{\bf{Experimental setup and coils}}
The main elements of the experimental setup are implemented on a non-magnetic aluminum optical table and are visible in Fig.~\ref{fig:Bench}.

\begin{figure}[bh]
\includegraphics[width=0.99\columnwidth]{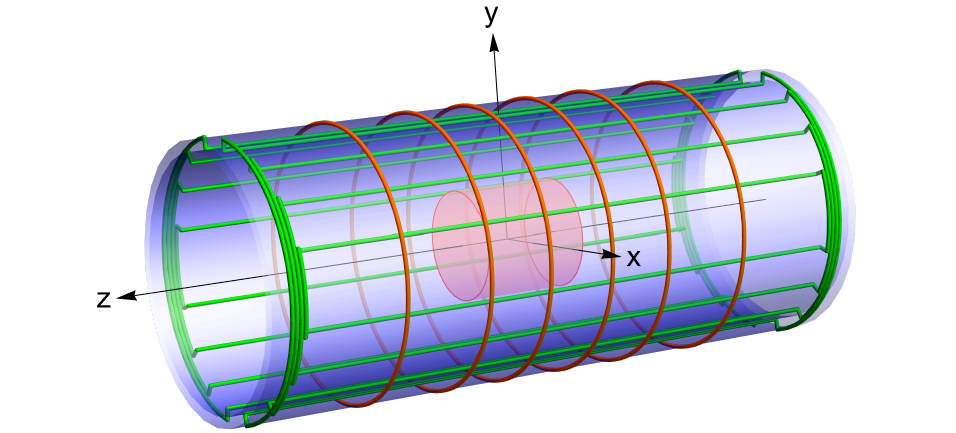}%
\caption{Wire
models of the $B_{1x}$ (green) and $B_{1z}$ (orange) coils
to scale versus a helium gas cell (pink). By design the $B_{1y}$ coil (omitted, for clarity) is similar to the $B_{1x}$ coil, with slightly longer windings (see Table~\ref{tab:Coils})
and a global 90$^\circ$ rotation.}%
\label{fig:B1coils_xz}%
\end{figure}

The design concept for the coils generating the transverse $B_{1x}$ and $B_{1y}$ fields is in Ref. \cite{Nacher2020}. A third coil comprising three pairs of circular windings is used to apply the longitudinal $B_{1z}$ field. The optimization approach is described in Ref.~\cite{Nacher2024}. Views of the $\bm{B}_{1}$ coils are given in Fig.~\ref{fig:Bench} and wire models are displayed in Fig.~\ref{fig:B1coils_xz}.

The coils are wound using 0.4-mm-diameter enameled copper wire on a 5-mm-thick, 12-cm-O.D., 30-cm-long Lucite cylinder prepared with suitably located end-slits for the transverse field coils, that have straight rungs inside the cylinder and end arcs outside the cylinder. Shallow grooves accommodate the $B_{1z}$ coil outer windings. The geometrical and electrical  characteristics of the coils are listed in  Table~\ref{tab:Coils} 
and Table~\ref{tab:Coils2}. %
\begin{table}[h]
\caption{Geometrical parameters of the $\bm{B}_1$ coils. The transverse-field coils consist of 4 pairs of saddle-like windings of half-lengths $h$ and half-angles $\alpha$. The $B_{1z}$ coil has 3 pairs of circular windings with half-separations $z$. All numbers of turns are listed, and coil elements are connected in series.}%
\begin{ruledtabular}
\begin{tabular}{c c c c c | c c}
 & \multicolumn{2}{c}{$B_{1x}$ coil}&\multicolumn{2}{c |}{$B_{1y}$ coil} &\multicolumn{2}{c}{$B_{1z}$ coil}\\ \hline
turns & $h$ (cm) & $\alpha$ ($^\circ$)  & $h$ (cm) & $\alpha$ ($^\circ$) & turns & $z$ (cm)\\
2 & 13.2 & 17.3 &  13.8 & 18.2 & 4 & 1.53 \\
4 & 13.2 & 38.5 &  13.8 & 38.6  & 4 & 4.42 \\
6 & 13.4 & 59.6 &  14.0 & 59.7 & 9 & 8.36 \\
6 & 13.6 & 81.3 &  14.2 & 81.2 \\
\end{tabular}
\end{ruledtabular}
\label{tab:Coils}%
\end{table}%
\begin{table}[h]
\caption{Electrical characteristics of the $\bm{B}_1$ coils.
Fields were also measured for DC currents and results for $B/I$ agree with computed values to better than 1\%.}%
\begin{ruledtabular}
\begin{tabular}{l c c c}
 & $B_{1x}$ coil & $B_{1y}$ coil & $B_{1z}$ coil\\ \hline
Computed $B/I$ ($\mu$T/A) & 217.9 & 218.1 &   157.5  \\
Measured inductance ($\mu$H)  & 275 & 288 & 101 \\
Measured resistance ($\Omega$)  & 4.14 & 4.29 & 1.94 \\
\end{tabular}
\end{ruledtabular}
\label{tab:Coils2}%
\end{table}

\begin{figure}[th]
\includegraphics[width=0.99\columnwidth]{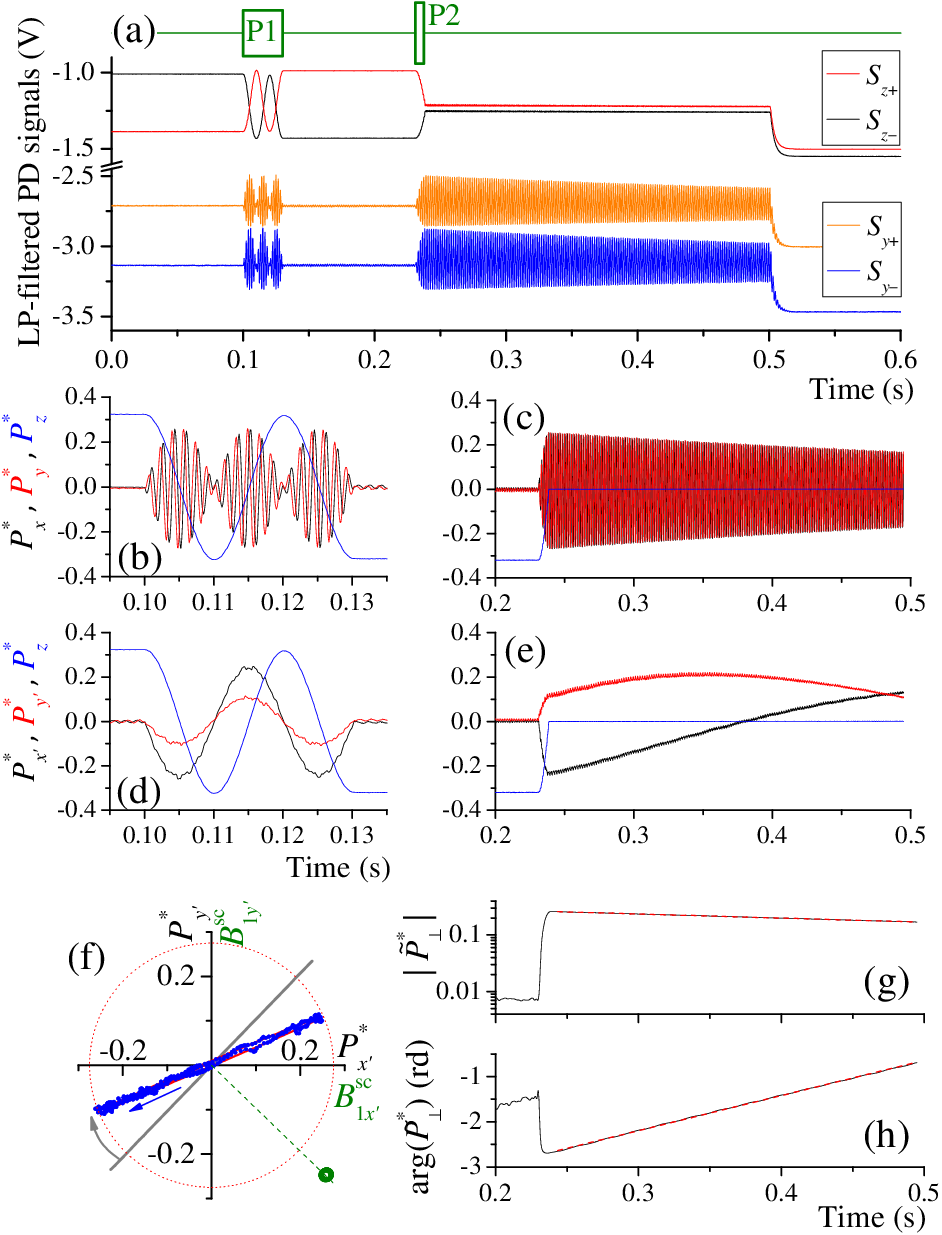}
\caption{Two-pulse
NMR experiment at 595~Hz (18.3 $\mu\mathrm{T}$) in $^{3}$He gas with optical detection on the C9 line component. (a): Recorded signals from the PZ and PY polarimeters (PX is omitted for clarity). RF pulses: P1 ($\theta =3\pi$, CP,
18-period long) and P2 ($\theta =\pi/2$, LP using the $B_{1x}$ coil, 4.5-period long). (b) and (c): $\bm{P}^*$ components inferred from optical signals during P1 (b) and during free evolution following P2 (c). (d) and (e): $\bm{P}^*$ components in the $x^\prime y^\prime z$ rotating frame (see text). (f): Projection of $\bm{P}^*$ during P1 onto the $x^\prime y^\prime $ plane. Blue points: data (starting as indicated by the arrow); red line: smoothed trajectory; red-dotted circle (0.275 radius), gray line (0.324 half-length), and green symbol (locus of the scaled $\bm{B}_{1}$-field): see text. (g), (h): Amplitude and phase of $\tilde{P}^*_\perp$ during free precession following P2.}%
\label{fig:NMRdata}%
\end{figure}

\paragraph{\bf{Examples of raw and processed data}}
Figure \ref{fig:NMRdata} displays an example of raw signals and of inferred components $P^*_u$ ($u=x,y,z$) of the apparent polarization  vector $\bm{P}^*$ when near-resonant rf pulses are applied (exact resonance occurs for frequency $f$ and field $B_f=2\pi f/\left|\gamma \right|$, with gyromagnetic ratio $\gamma$). %
Six sets of transmittance values $T_{u}^{+,-}$ are obtained from the recorded optical signals, scaled to their (time-averaged) post-discharge values. Following Ref.~\cite{Talbot2011}, the apparent polarization component $P^*_{u}$ along the probe propagation axis $u$ is computed from the reduced ratio of absorbances $R_{u}=r_{u}/r_{u}^{(0)},$ where $r_{u}=-\ln T_{u}^{+}/-\ln T_{u}^{-}$ and $r_{u}^{(0)}$ is a periodically assessed reference value obtained for null polarization ($P = 0$). As expected, $r_{u}^{(0)}$ weakly deviates from unity. For $u=z$, as a result of the V-shaped probe beam path, the polarization values computed for the polarimeter PZ, denoted by $P^*_{\mathrm V}$, are slightly affected by $P^*_{x}$. The corrected values for $P^*_{z}$ are inferred using
$P^*_{\mathrm{V}}=P^*_{z}\cos\alpha+P^*_{x}\sin\alpha,$
where 2$\alpha = 2.8^\circ$ is the angle of
the V-shape. Data reduction additionally involves suitable decimation for the deliberately oversampled data.

In the NMR experiments reported in this Letter, rectangular rf pulses are used. The first pulse (P1) generally uses a circularly-polarized (CP) field 
\begin{equation}
\bm B_1(t) = B_{1x} \cos(\omega t_\mathrm{p} + \phi_\mathrm{p}) {\bm {\hat x}} - B_{1y} \sin(\omega t_\mathrm{p} + \phi_\mathrm{p})  {\bm {\hat y}}
\label{Eq:B1CP}	
\end{equation} 
where $B_{1x}=B_{1y}$ and the phase of the pulse $\phi_\mathrm{p}=\pi/4$ so as to have balanced current jumps 
in the two rf coils ($\omega =2\pi f$ is the rf angular frequency and $t_\mathrm{p}$ is the time accrued from the start of the pulse). The negative sign in Eq.~\ref{Eq:B1CP} ensures a co-rotation of the CP field and of the precessing magnetization of $^3$He ($\gamma <0$) in our negatively oriented $\bm B$ field (as is the Earth's field). When P1 is a composite pulse (such as those yielding the trajectories displayed in Fig.~\ref{fig:wide}), 
Eq.~\ref{Eq:B1CP}	is defined piecewise with a phase $\phi_\mathrm{p}$ taking different values for the different pulse elements. 

In Fig.~\ref{fig:NMRdata}, with a pulse duration $\tau_\mathrm{p}=18/f$ (18 rf periods), P1 achieves a 
$\theta =3\pi$ rotation for an associated nominal amplitude $B_{1,\mathrm{n}}=B_f/12$ (at resonance, the nominal  amplitude of a CP rectangular pulse is defined as inducing a rotation $\theta =\left|\gamma \right| B_{1,\mathrm{n}} \tau_\mathrm{p}$).
The second pulse (P2) is a linearly-polarized (LP) pulse
applied using the $B_{1x}$ coil ($B_{1y}=0$ in Eq.~\ref{Eq:B1CP}) with a phase $\phi_\mathrm{p}=\pi/2$ %
to avoid current jumps. Its duration is 4.5 rf periods and it has twice the nominal amplitude of a CP field: $B_{1x}=2B_{1,\mathrm{n}}=B_f/9$ here.

Variations of photodiode signals in Fig.~\ref{fig:NMRdata}a clearly reveal the effects of the two pulses, with
forced Rabi nutation during P1 yielding swapped PZ signals (hence inverted
polarization) at the end of P1, and free Larmor precession following
P2. Selected representations of the corresponding apparent polarization vector changes are displayed in panels (b)-(h).  

The time-evolution of the components of $\bm{P}^*$ during the rf pulse P1 in the laboratory
frame (b; $x,$ $y,$ $z$ axes) or a frame rotating at the rf frequency 
(d, f; , $x^\prime ,$ $y^\prime ,$ $z$ axes) corresponds to expectations. 
In particular $P^*_{z}$ exhibits the slow cosine-like Rabi oscillation (b, d)
expected for the longitudinal nuclear polarization  $P_{z}$, and the projection 
$\bm{P}^*_{\perp}$ of the 3D-trajectory of $\bm{P}^*$ in the 
$x^\prime y^\prime$ plane (f)
is very close to the straight line expected for a resonant pulse. Note,
however, that the magnitude of $\bm{P}^*_{\perp}$ oscillates within
the dotted circle of radius 0.275 while $P^*_{z}$
oscillates in the range $\pm0.324.$ Moreover, the angle between $\bm{P}^*_{\perp}$
and the $\bm{B}_{1}$-field direction (the green symbols) differs from $90^{\circ}$,  
the value expected for the nuclear 
magnetization $\bm{P}_{\perp}$ (that would follow the thick gray line), here with an excess of
$23.5^{\circ}$ (the curved arrow).

The free precession signals displayed in the laboratory frame (c) and in the rotating frame (e--h) also correspond to expectations, with
slowly decaying transverse apparent polarization components
oscillating at the Larmor frequency. Panel (e) highlights the slow evolution
of the in-phase and out-of-phase components in the rotating frame, (g) the exponential decay of the
magnitude and (h) the phase drift, for which linear fits (the dashed red
lines) yield accurate values for the decay rate $1/T_{2}$ and for the magnitude and phase of $\bm{P}^*_{\perp}$ at the end of P2, that are also 
found to differ from those expected for the nuclear polarization following the pulse. 

The phase excess inferred from measurements during P1 or after P2 are
corrected for the independently characterized instrumental phase lag that is
mostly due to the anti-aliasing low-pass filters on photo-diode signals (e.g.
$4^{\circ}$ at 0.6~kHz, $37^{\circ}$ at 6~kHz). Additional phase corrections
(at most a few degrees) are performed for free precession signals, taking into account
off-resonance phase shifts resulting the from combined Bloch-Siegert shifts
(for the linearly-polarized P2 pulse) and Larmor frequency detuning. All these phase corrections
are included in the results plotted in Fig.~\ref{fig:datavsJDR}b. 
\nocite{*}
\bibliographystyle{unsrt}
\bibliography{OD-NMR}

\end{document}